\documentclass[%
superscriptaddress,
twocolumn,
 amsmath,amssymb,
 aps, prc
]{revtex4-2}

\usepackage{graphicx}% Include figure files
\usepackage{dcolumn}% Align table columns on decimal point
\usepackage{bm}% bold math
\usepackage[T1]{fontenc} % Needed for Polish Ogonek, for example
\usepackage{hyperref}% add hypertext capabilities
\hypersetup{colorlinks=true, citecolor=blue, urlcolor=blue, linkcolor=blue}
\usepackage{float}

\begin{document}
% ==============================================================
% TITLE
% ==============================================================
\title{\texorpdfstring{Investigation of a proposed isomeric state in ${}^{158}$Pm}{Investigation of a proposed isomeric state in 158Pm}}

\date{\today}

% ==============================================================
% ABSTRACT
% ==============================================================
             
\begin{abstract}

Isomeric states in nuclei along the $\textit{r}$-process nucleosynthesis path are important as they can influence final isotopic abundances. Specifically, for the odd-odd nucleus ${}^{158}\text{Pm}$, there are discrepancies between recent experiments and theoretical expectations. To resolve these issues the $A=158$ isobars of Sm, Pm, and Nd were investigated via $\beta$-decay spectroscopy conducted at the CARIBU facility at Argonne National Laboratory and using the X-Array coupled to the SATURN decay tape station. The results show that a previously reported 121-keV $\gamma$ ray associated with an isomer in ${}^{158}\text{Pm}$ is actually a decay from a short-lived excited state that is directly populated by the $\beta$ decay of ${}^{158}\text{Nd}$. In combination with other recent experiments, the information from this study strongly constrains the structure of the nuclei in the neutron-rich $A=158$ decay chain.

\end{abstract}

% ==============================================================
% AUTHORS
% ==============================================================
\author{S.~Waniganeththi}\email[email: ]{swanigane@bnl.gov}\affiliation{National Nuclear Data Center, Brookhaven National Laboratory, Upton, NY 11973}\affiliation{Department of Physics and Applied Physics, University of Massachusetts Lowell, Lowell, MA 01854}

\author{A.~M.~Rogers}\email[email: ]{Andrew\_Rogers@uml.edu}\affiliation{Department of Physics and Applied Physics, University of Massachusetts Lowell, Lowell, MA 01854}

\author{F.~G.~Kondev}\affiliation{Physics Division, Argonne National Laboratory, Lemont, IL 60439}

\author{C.~J.~Lister}\affiliation{Nuclear Science and Security Department, Brookhaven National Laboratory, Upton, NY 11973}

\author{D.~E.~M.~Hoff}\affiliation{Lawrence Livermore National Laboratory, Livermore, CA 94550}

\author{S.~P.~Byrne}\affiliation{Department of Physics and Applied Physics, University of Massachusetts Lowell, Lowell, MA 01854}

\author{M.~P.~Carpenter}\affiliation{Physics Division, Argonne National Laboratory, Lemont, IL 60439}

\author{P.~Chowdhury}\affiliation{Department of Physics and Applied Physics, University of Massachusetts Lowell, Lowell, MA 01854}

\author{J.~A.~Clark}\affiliation{Physics Division, Argonne National Laboratory, Lemont, IL 60439}

\author{P.~A.~Copp}\altaffiliation{current address: Los Alamos National Laboratory, Los Alamos, NM 87545}\affiliation{Physics Division, Argonne National Laboratory, Lemont, IL 60439}

\author{E.~J.~Gass}\affiliation{Department of Physics and Applied Physics, University of Massachusetts Lowell, Lowell, MA 01854}

\author{D.~J.~Hartley}\affiliation{Department of Physics, U.S. Naval Academy, Annapolis, Maryland 21402}

\author{T.~Lauritsen}\affiliation{Physics Division, Argonne National Laboratory, Lemont, IL 60439}

\author{S.~Lopez-Caceres}\altaffiliation{current address: Physics Division, Argonne National Laboratory, Lemont, IL 60439}\affiliation{Department of Physics and Astronomy, Louisiana State University, Baton Rouge, LA 70803} 

\author{S.~T.~Marley}\affiliation{Department of Physics and Astronomy, Louisiana State University, Baton Rouge, LA 70803}

\author{E.~A.~McCutchan}\affiliation{National Nuclear Data Center, Brookhaven National Laboratory, Upton, NY 11973}

\author{A.~J.~Mitchell}\affiliation{Department of Nuclear Physics and Accelerator Applications, Australian National University, Canberra, ACT 2601}

\author{G.~E.~Morgan}\altaffiliation{current address: Department of Physics \& Astronomy, 
Texas A\&M University, College Station, TX 77843}\affiliation{Department of Physics and Astronomy, Louisiana State University, Baton Rouge, LA 70803}\affiliation{Physics Division, Argonne National Laboratory, Lemont, IL 60439}

\author{C.~Morse}\affiliation{National Nuclear Data Center, Brookhaven National Laboratory, Upton, NY 11973}

\author{C.~M\"uller-Gatermann}\affiliation{Physics Division, Argonne National Laboratory, Lemont, IL 60439}

\author{W.~Reviol}\affiliation{Physics Division, Argonne National Laboratory, Lemont, IL 60439}

\author{G.~Savard}\affiliation{Physics Division, Argonne National Laboratory, Lemont, IL 60439}

\author{D.~Seweryniak}\affiliation{Physics Division, Argonne National Laboratory, Lemont, IL 60439}

\author{K.~Sharma}\altaffiliation{current address: TRIUMF, 4004 Wesbrook Mall, Vancouver, BC V6T 2A3, Canada}\affiliation{Department of Physics and Applied Physics, University of Massachusetts Lowell, Lowell, MA 01854}

\author{M.~Siciliano}\affiliation{Physics Division, Argonne National Laboratory, Lemont, IL 60439}

\author{Y.~Zhu}\affiliation{Department of Physics and Applied Physics, University of Massachusetts Lowell, Lowell, MA 01854}

\keywords{isomer, $\beta$-decay, rare earth peak}
\maketitle

% ==============================================================
% INTRODUCTION
% ==============================================================
\section{\label{sec:Introduction}Introduction}

Approximately half of the heavy elements in the universe are thought to be formed through the rapid neutron-capture process ($\textit{r}$-process), passing through isotopes whose properties are largely unknown but have a major impact on nucleosynthesis pathways \cite{Arnould2007, Mumpower2012AJ, Mumpower2012prc}. 
In the solar-system $\textit{r}$-process abundance pattern, two pronounced peaks appear near mass numbers $A=130$ and $A=195$. These features arise as the $\textit{r}$-process path crosses the neutron closed shells at $N=82$ and $N=126$, where nuclei have relatively long $\beta$-decay half-lives that act as bottlenecks, leading to the accumulation of material at these masses \cite{Burbidge1957}. Between these two major peaks lies a smaller, broader feature around $A=165$, known as the rare earth peak (REP).
The REP in the solar elemental-abundance pattern represents a fascinating nucleosynthesis signature primarily attributed to the $\textit{r}$-process occurring during explosive stellar events. This peak, centered around elements like lanthanum and cerium, forms when the neutron-capture flow encounters stable regions or “waiting points” during neutron freeze-out phases, where declining neutron densities and temperatures slow further nucleosynthesis. This freeze-out creates accumulation points in the abundance pattern as unstable nuclei decay toward stability through specific $\beta$-decay pathways \cite{Surman1997}. However, the enhanced REP observed in the solar-abundance pattern is still not fully understood. A better understanding of this peak can provide key insights into both the nuclear physics input and the astrophysical conditions at potential $r$-process sites \cite{Mumpower2012AJ, Mumpower2012prc}. For example, it has been suggested that the fission cycling around mass number $A=278$ plays a significant additional role ~\cite{Goriely2013}, and introduces neutron star mergers as the main site of the $\textit{r}$-process. The precise structure of the REP peak is strongly influenced by $\beta$-decay rates and neutron-separation energies of neutron-rich nuclei far from stability. Understanding these decay paths is crucial for tracing the astrophysical origins of these elements, constraining the physical conditions in $\textit{r}$-process sites like neutron-star mergers or certain supernovae, and explaining why light rare-earth elements are more abundant in our solar system than would otherwise be expected from simple nucleosynthesis models.

One line of current experimental investigation of the REP peak is to focus on low-lying isomers, that
can have a substantial influence on nucleosynthesis pathways \cite{Hoff_2023}. The emergence of evidence for a deformed sub-shell gap at $N=98$ has significantly refined our understanding of structure in the lanthanide region, particularly the stabilization of large, near-axial deformation, \cite{Simpson2009,wang2014, Hartley2018, Yates2023, Bhattacharyya2018}. The Nilsson model~\cite{Nilsson1955} is remarkably reliable in predicting the quasi-particle states near the Fermi surface in this region. Many of the odd-odd isotopes are known to have long-lived, low-lying ($\lesssim{}300$~keV) isomers \cite{Jain1998, BOISSON1976, Ward2019}. These arise from the odd-proton and odd-neutron coupling with their angular momentum either aligned (high-J) or anti-aligned (low-J) with the deformation. In well-deformed nuclei, the projection of the total angular momentum onto the symmetry axis, labeled $K$, becomes a good quantum number. The large spin difference between high-J and low-J is the main cause of the isomerism, as electromagnetic decays are inhibited and involve high multiple radiation with L=4 or greater. The Gallagher-Moskowski \cite{Gallagher1958} rules work well and accurately predict the relative position of the high- and low-J states \cite{Orford2020}. 

The isotope $^{158}\text{Nd}$, which undergoes $\beta$ decay to $^{158}\text{Pm}$, plays a significant role in shaping the rare-earth peak of the $r$-process abundance distribution. Isomer spectroscopy of $^{158}\text{Pm}$ has been conducted at RIKEN \cite{Yokoyama2015}, where $^{158}\text{Pm}$ ions were produced by projectile fragmentation of a $^{238}\text{U}$ beam. A single delayed $\gamma$ ray at 121~keV was observed, with a half-life significantly longer than the 16-$\mu$s inspection time, although the lifetime could not be determined. 

Improvements in Penning trap mass spectrometry have allowed for the direct, unambiguous measurement of the excitation energy for some of these isomers. A recent experiment~\cite{Orford2020} was conducted at the Canadian Penning Trap spectrometer (CPT) located at Argonne National Laboratory. They observed isomers in several adjacent isotopes in this region, but they did not observe any evidence for an isomer in ${}^{158}$Pm.

This investigation aimed to clarify the isomer by studying the $\beta$ decay of ${}^{158}$Nd to excited states in ${}^{158}$Pm. Currently, there is no spectroscopic information on the $\beta$-decay of ${}^{158}$Nd \cite{NICA2017}. These data also allowed us to study the decay of ${}^{158}$Pm and extend the information on the excited states in ${}^{158}$Sm.

% ==============================================================
% EXPERIMENT
% ==============================================================
\section{\label{sec:Experiment} Experiment}

A neutron-rich $A=158$ isobaric cocktail beam was produced at the Californium Rare Isotope Breeder Upgrade (CARIBU) facility \cite{SAVARD2008, Dickerson2013, SAVARD2016} at Argonne National Laboratory (ANL). The beam was purified using the isobar separator \cite{Davids2008}; however, the multi-reflection time-of-flight (MRTOF) system was not employed. The resulting beam, composed of ${}^{158}$Nd, ${}^{158}$Pm, ${}^{158}$Sm, and ${}^{158}$Eu, with half lives (820~ms, 4.8~s, 5.3~min, 45.9~min)\cite{NICA2017158} respectively, was delivered via the low-energy beamline to the experimental station. 

The ions were implanted into a movable tape at the center of the SATURN (Scintillator And Tape Using Radioactive Nuclei) system, which provided $\beta$-particle detection using a large-volume cylindrical plastic “well” scintillator. The tape-transport system was used to remove long-lived activity from the counting region. Further details of the SATURN system are given in Ref.~\cite{MITCHELL2014}. The tape cycle was optimized based on the half-life of ${}^{158}$Pm, $T_{1/2}$ = 4.8(5)~s \cite{NICA2017}. Each cycle consisted of a 2-s background period (beam off), a 20-s implantation period (beam on), and a 20-s decay period (beam off), followed by tape movement and an additional 3-s background measurement. A separate, longer tape cycle was also performed to study the longer-lived isotopes ${}^{158}$Sm and ${}^{158}$Eu; however, those results are not the focus of the present work.
A standard $^{90}\text{Sr}/^{90}\text{Y}$ $\beta$-source was used to calibrate the efficiency of the plastic scintillator.

$\gamma$ rays following $\beta$ decay were detected with the X-Array spectrometer surrounding the implantation point. The array comprised five HPGe clover detectors: four standard clovers (160\%), each with four 60~mm $\times$ 60~mm crystals arranged in the vertical plane, and one “Super-Clover” (230\%) with 70~mm $\times$ 70~mm crystals positioned in the horizontal plane facing the beam. Energy and efficiency calibrations were performed using ${}^{207}$Bi, ${}^{56}$Co, and ${}^{152}$Eu sources placed at the implantation position within the scintillator. 
%The X-Array data acquisition was operated in coincidence with $\beta$ signals from the scintillator, providing $\beta$-gated $\gamma$-ray measurements.
The X-Array digital data acquisition system was operated in a triggerless mode, with coincidence relationships constructed offline in software, enabling $\beta$-gated $\gamma$-ray spectroscopy.
% ==============================================================
% EXPERIMENTAL RESULTS
% ==============================================================
\section{\label{sec:Experimental_Results} Results}

The $\beta$ decay of ${}^{158}$Nd and ${}^{158}$Pm was investigated using $\beta$–$\gamma$, and $\beta$–$\gamma-\gamma$ coincidence measurements. The resulting $\gamma$-ray spectra were employed to construct level schemes for ${}^{158}$Pm and ${}^{158}$Sm and to determine ground-state-decay half-lives for ${}^{158}$Nd and ${}^{158}$Pm. As the 45-s tape cycle was optimized for the ${}^{158}$Pm $\rightarrow$ ${}^{158}$Sm $\beta$ decay, results for ${}^{158}$Pm are presented first, followed by those for the ${}^{158}$Nd $\rightarrow$ ${}^{158}$Pm decay.

\subsection{\label{subsec:Experimental_Results_158Pm}\texorpdfstring{${}^{158}$Pm $\boldsymbol{\beta\gamma}$-decay spectroscopy}{158Pm beta-gamma decay spectroscopy}}

The $\gamma$-rays in coincidence with $\beta^{-}$ particles during the beam-on and beam-off portion of the 40-s time window are presented in Fig.~\ref{fig:158Pmbetagamma}. 18 new $\gamma$-rays are observed and are attributed to the de-excitation of low-lying levels of ${}^{158}$Sm. The transitions observed during beam-off time period and their intensities are summarized in Table~\ref{tab:158Sm_gamma_I}. The time distributions of each $\gamma$-ray were determined and found to be consistent with the measured half-life within 2$\sigma$, thus confirming that the origin is from the decay of the parent ${}^{158}$Pm (further discussed in Sec.~\ref{subsubsec:Half_life158Pm}).

\subsubsection{\label{73keV_state}\texorpdfstring{$\textbf{73-keV state}$}{73-keV state}}

A prior $\beta$-decay experiment could only establish the 73-keV transition depopulating the 73-keV, 2$^{+}$ level in ${}^{158}$Sm \cite{Greenwood1987prcr}. In the present work, $\gamma\gamma$ coincidences were used to construct a significantly expanded level scheme for ${}^{158}$Sm. 

\begin{figure}
    \centering
    \includegraphics[scale=0.32]{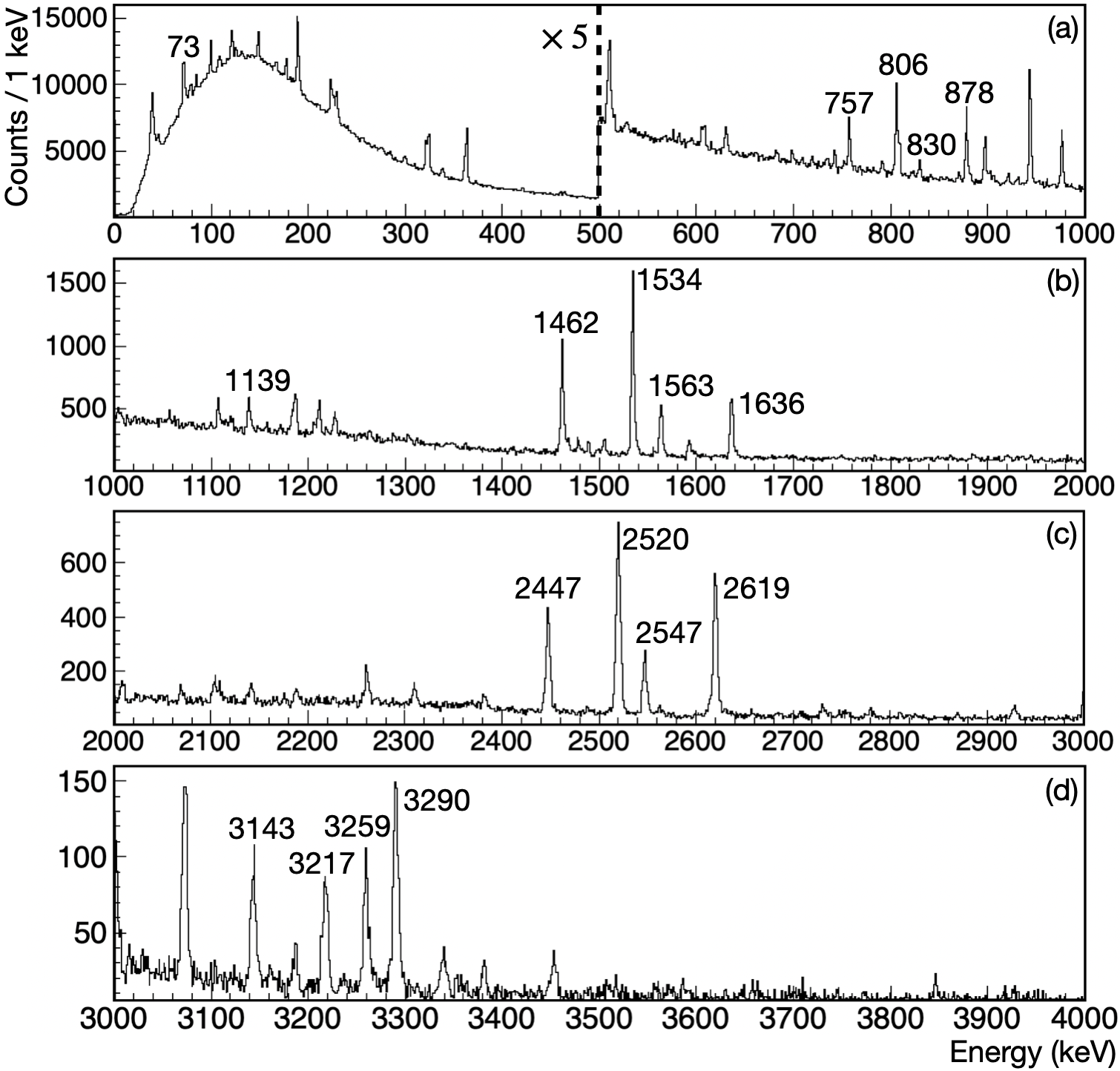}
    \caption{$\beta$-gated $\gamma$-ray spectra for A=158 isobar in energy ranges from (a) 0 to 1000~keV, (b) 1000 to 2000~keV, (c) 2000 to 3000~keV, and (d) 3000 to 4000~keV. The peaks labeled in black indicate gamma ray transitions corresponding to the de-excitation of ${}^{158}$Sm following the $\beta$-decay of ${}^{158}$Pm. For clarity, the scale from 500~keV to 1000~keV in panel (a) has been increased by a factor of 5.}
    \label{fig:158Pmbetagamma}
\end{figure}

\begin{figure}
    \centering
    \includegraphics[scale=0.22]{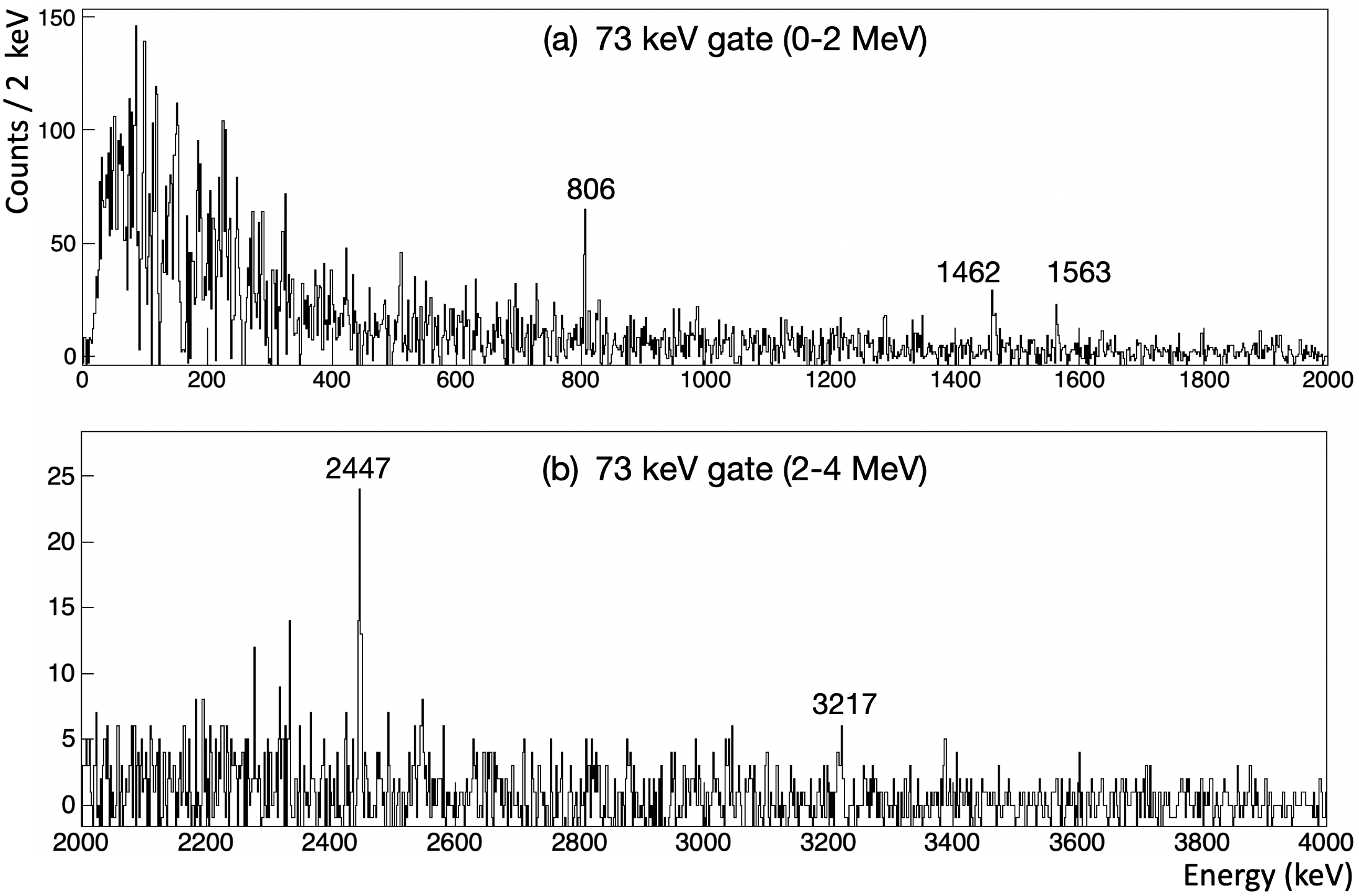}
    \caption{Coincidence spectra used to determine $\gamma$-ray level structure of ${}^{158}$Sm. Compton background subtracted $\beta\gamma\gamma$ coincidence spectra of 73~keV in energy ranges from (a) 0 to 2000~keV and (b) 2000 to 4000~keV.}
    \label{fig:72bgg}
\end{figure}

\begin{figure}
    \centering
    \includegraphics[scale=0.21]{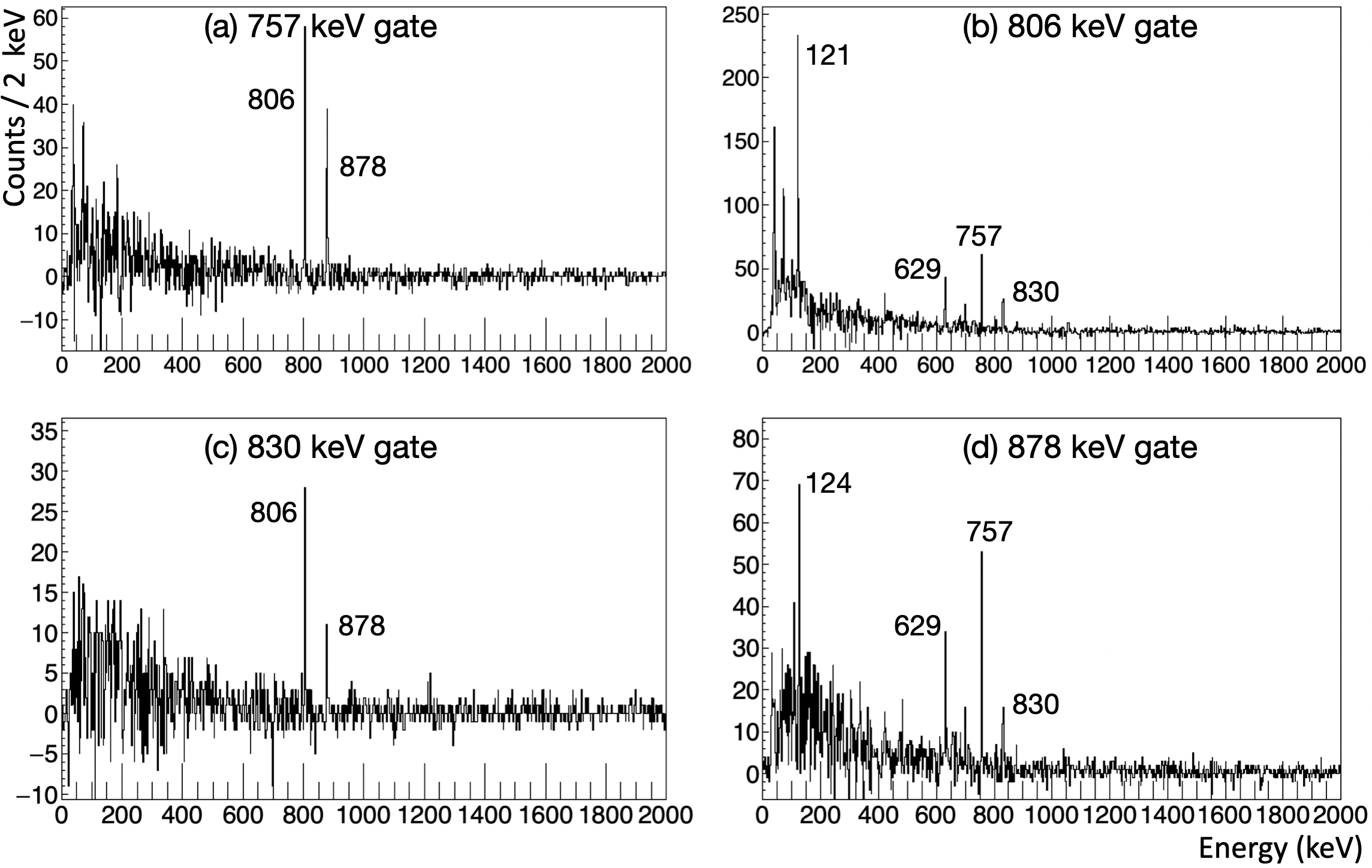}
    \caption{A selection of Compton-background-subtracted $\beta\gamma\gamma$ coincidence spectra that reveal the level structure of ${}^{158}$Sm. A gate on the (a) 757~keV, (b) 806~keV, (c) 830~keV, and (d) 878~keV  $\gamma$-ray energy peaks is shown. In the subset (b) a coincidence $\gamma$-ray energy peak at 121~keV is observed due to the overlapping of peaks 806 and 809~keV. Furthermore, in both 806 and 878~keV gates a coincidence $\gamma$-ray energy peaks at 124 and 629~keV are observed. Further evidences were not found to place these transitions in the ${}^{158}$Sm level structure.}
    \label{fig:158Pmbetagg1}
\end{figure}

A strong 73-keV $\gamma$-ray is observed in the $\beta\gamma$ spectrum shown in Fig.~\ref{fig:158Pmbetagamma}. The transitions of 806, 1462, 1563, 2447, and 3217~keV decay into the 73-keV level as shown in the 73-keV gated $\beta$–$\gamma-\gamma$ spectrum Fig.~\ref{fig:72bgg} (a). The transitions of 878, 1534, 1636, 2520, and 3290~keV are all 73~keV higher in energy than those listed previously, suggesting they are parallel transitions to the ground state. 

\subsubsection{\label{subsec:878keV_state}\texorpdfstring{$\textbf{878-keV state}$}{878-keV state}}

A new level at 878-keV is established based on two depopulating transitions, an 806-keV transition to the 2$^{+}$ state and an 878-keV transition to ground state. Evidence for these placements is given in Fig.~\ref{fig:72bgg} (a) and Fig.~\ref{fig:158Pmbetagg1} (a). In a gate on the 73-keV, 2$^{+}$~$\xrightarrow{}$~0$^{+}$ transition, only the 806-keV transition is observed, whereas in a gate on the 757-keV transition proposed to populate the 878-keV level, both 806- and 878-keV depopulating transitions are observed.

\subsubsection{\label{subsec:Highlying_states}\texorpdfstring{$\textbf{High-lying states}$}{High-lying states}}

The third excited state is placed at 1139~keV based on the observation of 1139-keV $\gamma$-ray. The next excited state is placed at 1534~keV because of the strong coincidence observed with a 1462-keV in the 73-keV gate, as shown in Fig.~\ref{fig:72bgg} (a). Furthermore, this state is depopulated by a 1534-keV $\gamma$-ray directly to the ground state shown in Fig.~\ref{fig:158Pmbetagamma}. The fifth excited state is placed at 1636~keV based on the strong coincidence observed at the energy of 1563~keV in the 73-keV gate as shown in Fig.~\ref{fig:72bgg} (a). Furthermore, this state is depopulated by a 1636~keV $\gamma$-ray directly to the ground state shown in Fig.~\ref{fig:158Pmbetagamma}. The transition 757~keV is placed between 1636 and 878~keV states as strong coincidences are observed between 806 and 757~keV $\gamma$-rays (see Fig.~\ref{fig:158Pmbetagg1} (a) and (b)). The next excited state is placed at 1708~keV due to the strong coincidence observed at the energy of 830~keV in the 806~keV gate, as shown in Fig.~\ref{fig:158Pmbetagg1} (b). The excited state is placed at 2520~keV based on the strong coincidence observed at the energy of 2447~keV in the 73~keV gate as shown in Fig.~\ref{fig:72bgg} (a). Furthermore, this state is depopulated by a 2520~keV $\gamma$-ray directly to the ground state shown in Fig.~\ref{fig:158Pmbetagamma}. 

Four excited states are proposed at energies of 2547, 2619, 3143, and 3259~keV. These placements are proposed based on the lack of coincidences observed for these $\gamma$-ray transitions. In total, this tentative level scheme contains eleven new levels and seventeen new $\gamma$-ray transitions.

\subsection{\label{subsubsec:Half_life158Pm}\texorpdfstring{${}^{158}$Pm half-life measurement}{158Pm half-life measurement}}

\begin{figure}
    \centering
    \includegraphics[scale=0.22]{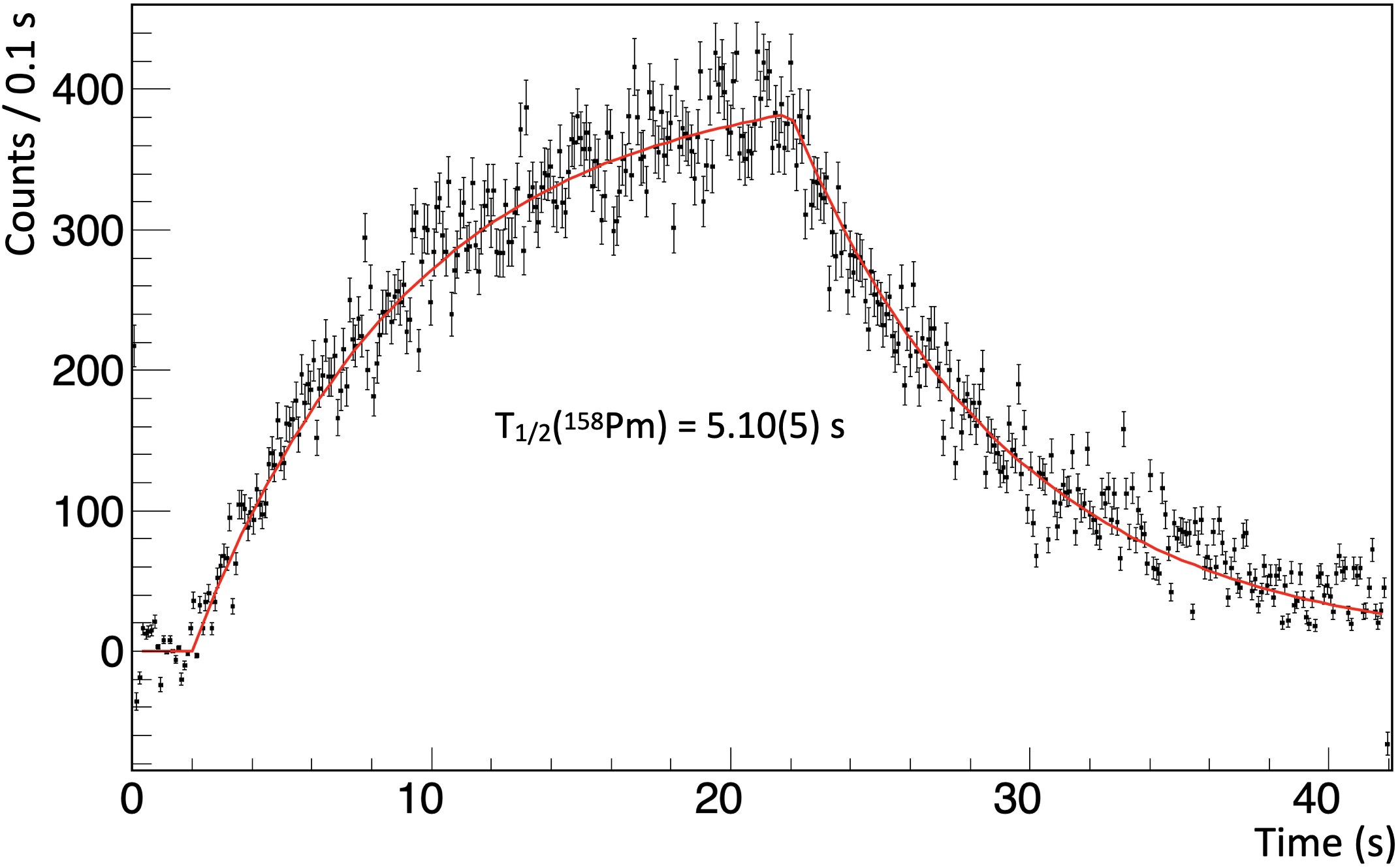}
    \caption{The summed time distribution of all identified $\gamma$-ray transitions associated with the $\beta$-decay of ${}^{158}$Pm. Each individual $\gamma$ ray was gated, and the Compton background was subtracted before summing the corresponding time spectra. The growth and the decay time fit with an exponential function, and a constant background results in the combined fit shown in red. The half-life extracted (from growth and decay) for ${}^{158}$Pm is $t_{1/2}$ = 5.10(5)~s, where the uncertainty is composed of the statistical and systematic error added in quadrature.}
    \label{fig:158Pmdecay_linear}
\end{figure}

The decay curve for $\beta$-gated $\gamma$ events correlated with the decay of ${}^{158}$Pm is shown in Fig.~\ref{fig:158Pmdecay_linear}. The $\beta$-decay daughter (${}^{158}$Sm $T_{1/2}$ = 5.30(3)~min \cite{NICA2017}) has a half-life significantly longer than the correlation window of 45~s. Consequently, the daughter's contribution was neglected as it would not significantly affect the half-life of the parent when gated on a $\gamma$-ray. A constant background and a single exponential function were found to provide a satisfactory fit to the data. The half-life was determined by a reduced $\chi^{2}$-minimization fit, which provided a value of 5.10(5)~s for ${}^{158}$Pm where the uncertainty includes both statistical ($\pm$0.03~s) and systematic ($\pm$0.04~s) contributions combined in quadrature.
The systematic uncertainty was estimated by varying the binning as well as the beginning and end of the fit range. A higher precision is achieved from the increase in statistics compared to previous measurements. Consequently, we adopt the higher precision half-life of 5.10(5)~s for ${}^{158}$Pm. This measured half-life agrees with the current evaluated ENSDF value of $4.8(5)$~s \cite{NICA2017}.

\subsection{\label{subsubsec:gamma_ray_spectroscopy}\texorpdfstring{${}^{158}$Nd \boldsymbol{$\beta\gamma$}-decay spectroscopy}{ 158Nd beta-gamma decay spectroscopy}}

\begin{figure}
    \centering
    \includegraphics[scale=0.38]{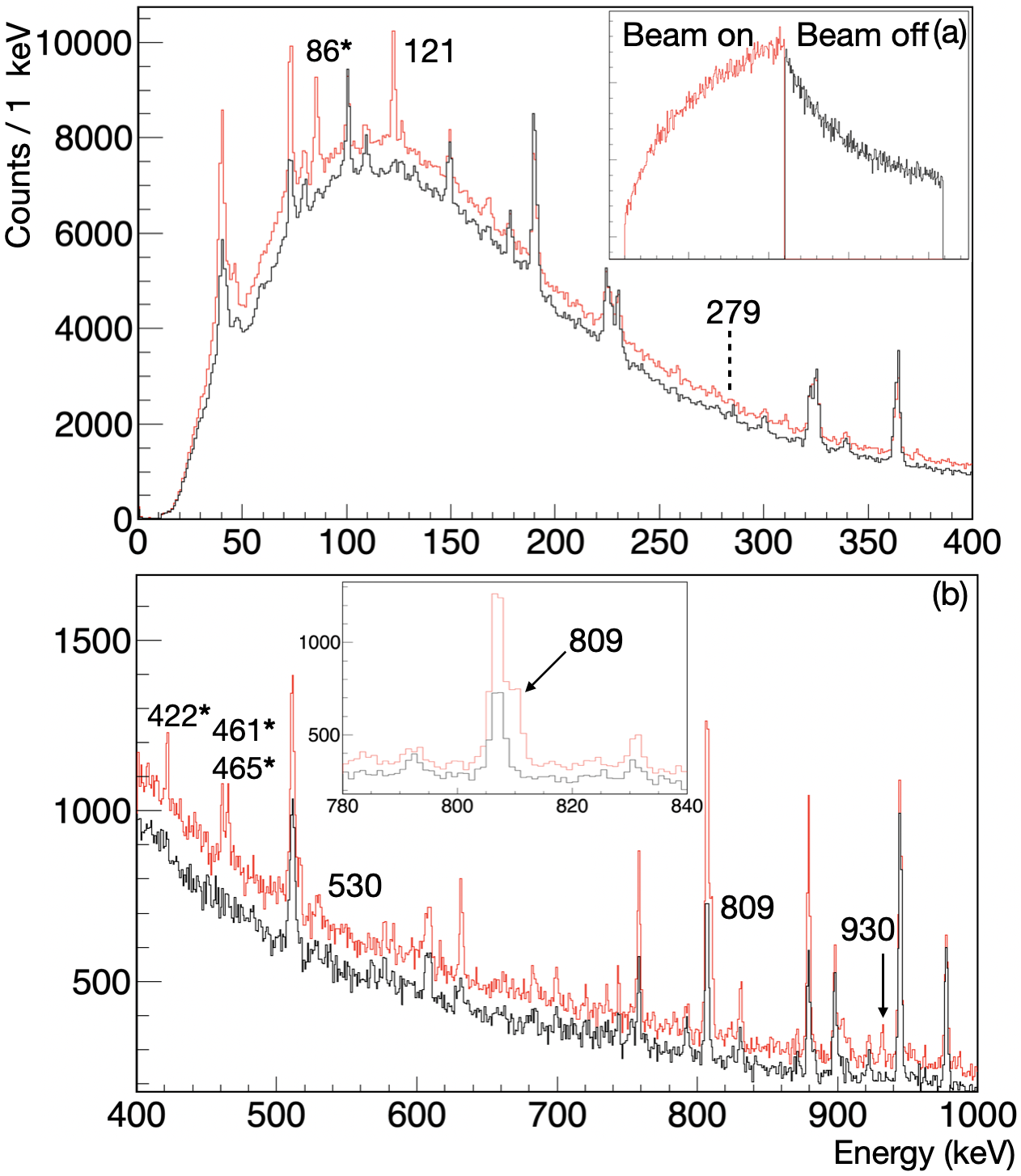}
    \caption{$\beta$-gated $\gamma$-ray energy spectrum forA=158 isobar (a) 0 to 400~keV, (b) 400 to 1000~keV. $\beta\gamma$-events in the beam-on period of 20~s are shown in red, and the beam-off period of 20~s in black. The peaks labeled in black indicate transitions corresponding to the de-excitation of ${}^{158}$Pm following the $\beta$-decay of ${}^{158}$Nd. The inset in panel (a) illustrates the beam-on and beam-off periods in a tape cycle. The inset in panel (b) illustrates an expanded (780-840~keV) energy region for clarity of 809~keV peak identification as it overlaps with 806~keV $\gamma$-ray from ${}^{158}$Sm. All labeled peaks were observed to be fast-decaying components in the beam.}
    \label{fig:158Ndbetagamma}
\end{figure}

The $\gamma$-rays in coincidence with $\beta^{-}$ particles during the tape cycle are presented in Fig.~\ref{fig:158Ndbetagamma}, with the red and black colored spectra corresponding to the 20 s beam-on and beam-off periods, respectively. 
Any $\gamma$-ray transition that is prominent in the beam-on spectrum and weak in the beam-off spectrum could be attributed to the decay of ${}^{158}$Nd due to its short half-life. Five transitions at energies of 121, 279, 530, 809, and 930~keV exhibit a very short decay time and are attributed to the $\beta$ decay of ${}^{158}$Nd. This observation is consistent with the previously reported half-life measurement of 0.820$^{+15}_{-36}$~s \cite{Wu2017} and will be further discussed in Sec.\ref{subsubsec:Half_life158Nd}. 

\begin{figure}
    \centering
    \includegraphics[scale=0.21]{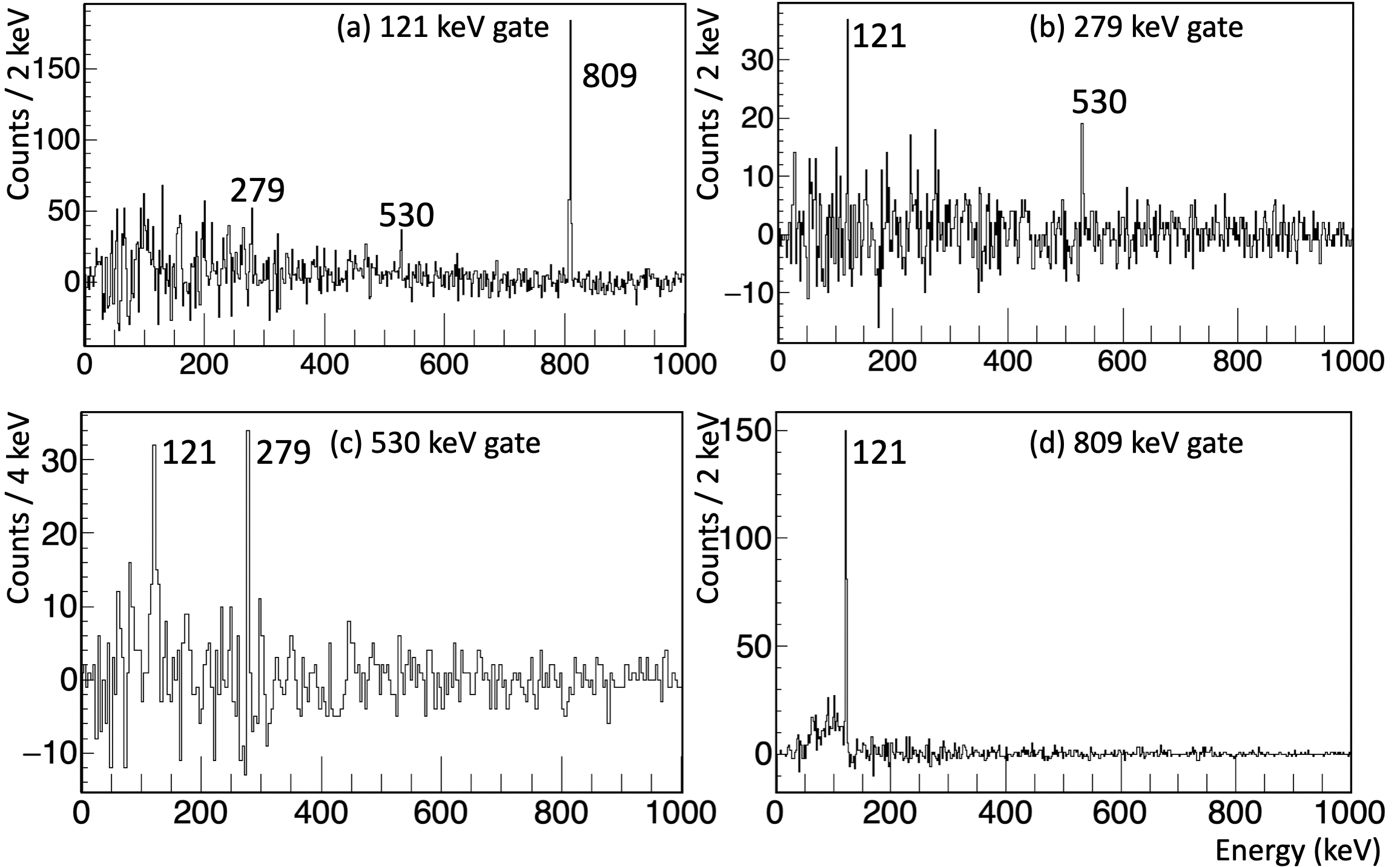}
    \caption{A selection of $\beta\gamma\gamma$-coincidence spectra that reveal the level structure of ${}^{158}$Pm. (a) A gate on the 121-keV line shows the clear presence of an 809-keV transition. 279-and 530-keV peaks are also observed. (b) A gate on the 279-keV line, showing its coincidence relationships with 121 and 530-keV. (c) A gate on the 530-keV transition reveals the placement of the upper 930-keV state. (d) A gate on the 809-keV clearly shows a 121-keV transition.}
    \label{fig:158Nd_gg}
\end{figure}

$\gamma\gamma$ coincidences were used to establish the level structure of ${}^{158}$Pm. The panels in Fig.~\ref{fig:158Nd_gg} show the relevant $\beta\gamma\gamma$ coincidence spectra.
Figure~\ref{fig:158Nd_gg}(a) shows the result of a gate on the 121-keV photo-peak, indicating a strong 809-keV and weak 279- and 530-keV transitions in coincidence. A new level at 400~keV is established as the basis of the depopulating transition, a 279~keV transition to the 121-keV state. 
Furthermore, a level at 930~keV is also placed considering a 530-keV depopulating transition to the 400-keV state. The 530-keV $\gamma$ transition is in coincidence with the 121- and 279-keV transitions (Figs.~\ref{fig:158Nd_gg} (a) and (b)) while the 809~keV $\gamma$-ray is solely coincident with the 121-keV $\gamma$-ray (Fig.~\ref{fig:158Nd_gg} (d)). A short half-life was additionally observed for the peaks at 86, 422, 461, and 465 keV. However, as no coincidences were identified, these transitions could not be assigned to ${}^{158}$Pm.

\subsection{\label{subsubsec:Half_life158Nd} \texorpdfstring{${}^{158}$Nd half-life measurement}{158Nd half-life measurement}}

\begin{figure}
    \centering
    \includegraphics[scale=0.22]{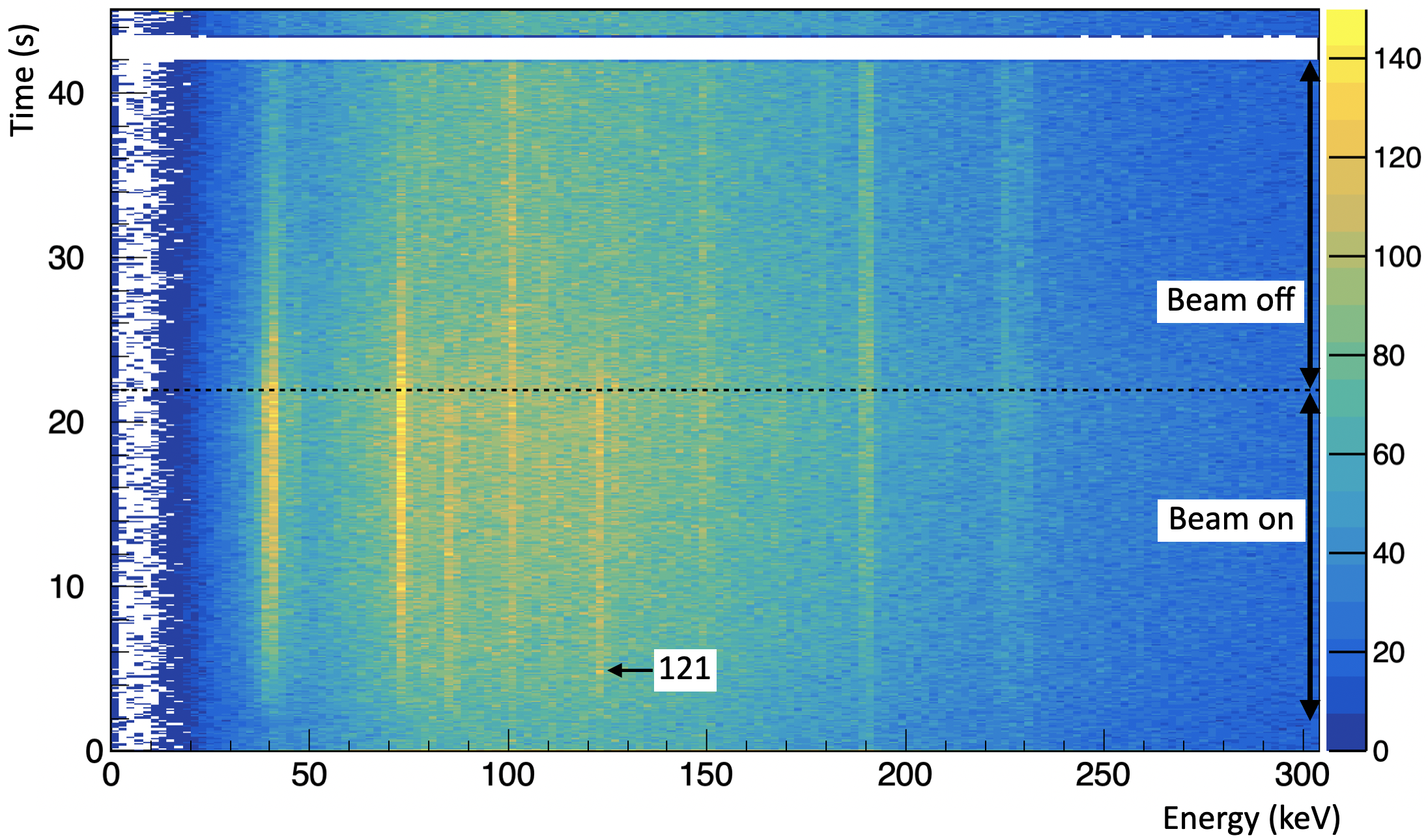}
    \caption{The $\gamma$-ray energy versus tape cycle time matrix for ${}^{158}$Nd $\beta$-decay. The 121~keV $\gamma$-ray quickly disappears once the beam is switched off. The color scale represents the number of counts, and the dashed line represents the beam off at $t$ = 22~s.}
    \label{fig:121_EvsT}
\end{figure}

The energy-time matrix for the $\gamma$-rays associated with the $\beta$-decay daughters of implanted ions is shown in Fig.~\ref{fig:121_EvsT}. One of the key features of Fig.~\ref{fig:121_EvsT} is the clear visualization of the time distribution of different $\gamma$-rays. The 121-keV $\gamma$ ray appears intense in the 2 to 22~s time range (beam on time). The beam switches off at $t$=22~s, as shown by the dashed horizontal line in Fig.~\ref{fig:121_EvsT}. The intensity of 121-keV $\gamma$ ray quickly falls off within a second or two after the beam is switched off, justifying that 121-keV $\gamma$ ray has a time distribution in the range of half a second to a second.

\begin{figure}
    \centering
    \includegraphics[scale=0.28]{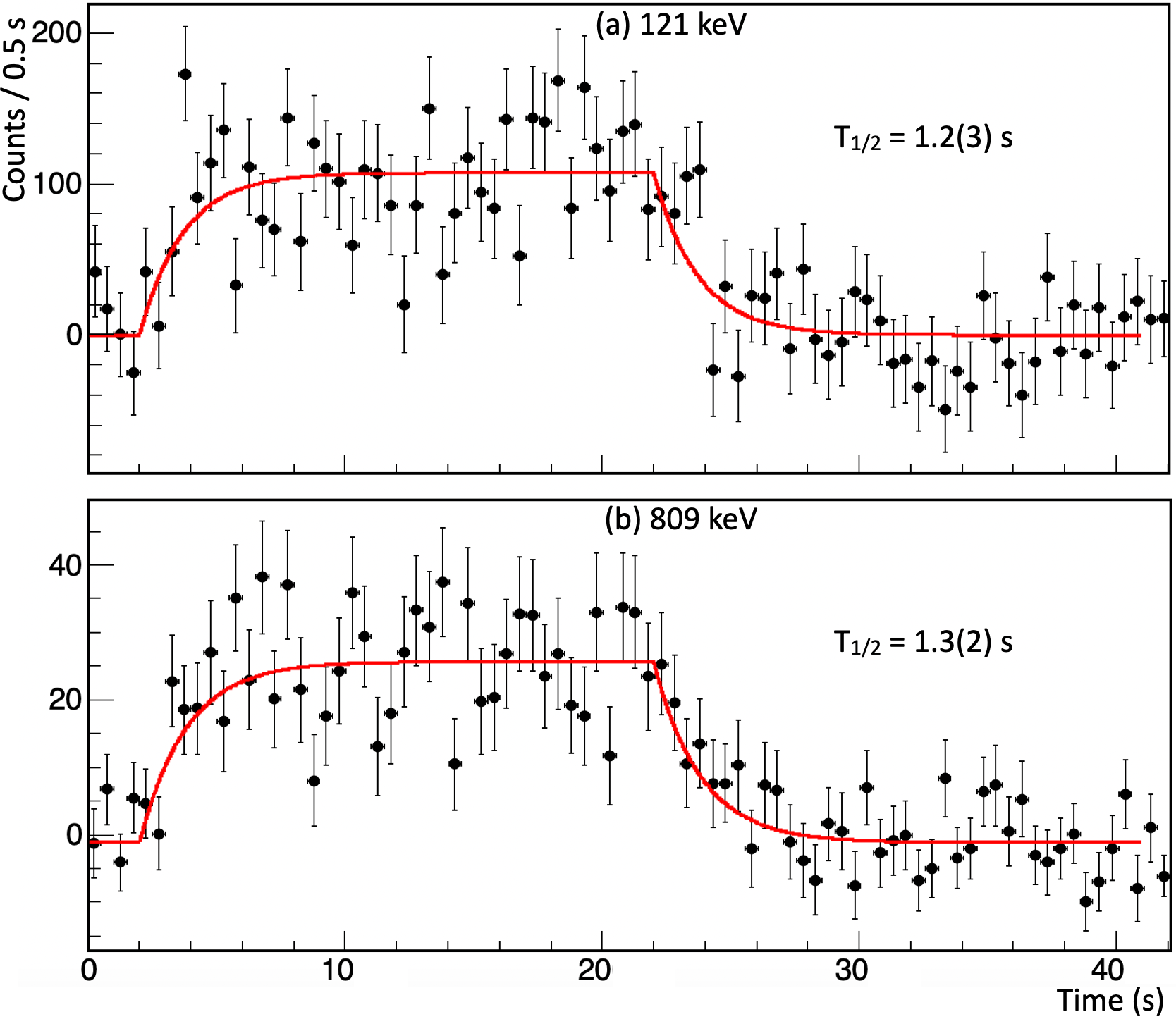}
    \caption{The time distribution of the (a) 121-keV, (b) 809-keV $\gamma$-ray transitions associated with the $\beta$-decay of ${}^{158}$Nd. The growth and the decay time fit with an exponential function, and a constant background results in the combined fit shown as a red line. The time distribution of the 121 and 809-keV $\gamma$-rays is 1.2(3)~s and 1.3(2)~s, where the uncertainty is purely statistical.}
    \label{fig:158Ndhalflife_mtd2}
\end{figure}

To determine the half-life of ${}^{158}$Nd, the Compton background-subtracted build-up and decay curves of the 121- and 809-keV $\gamma$ rays were analyzed, as shown in Fig.~\ref{fig:158Ndhalflife_mtd2}. The time distributions were fitted with a function describing constant ${}^{158}$Nd implantation, including build-up, saturation, and decay components.
The resulting half-lives, obtained from reduced $\chi^{2}$ minimization, are 1.2(3)~s and 1.3(2)~s for the 121- and 809-keV transitions, respectively, where the quoted uncertainties are only statistical. These values are consistent within 1$\sigma$. Additional $\gamma$ rays at 279, 530, and 930~keV, attributed to ${}^{158}$Nd decay, were not included in the analysis due to insufficient statistics for reliable time distributions.
A weighted average of 1.3(2)~s is therefore adopted for the ${}^{158}$Nd half-life. This value is longer and in contention with the evaluated more precise ENSDF value of 0.820$^{+15}_{-36}$~s \cite{Wu2017, NICA2017}.

% ==============================================================
% ANALYSIS
% ==============================================================
\section{ANALYSIS} \label{sec:analysis}

\subsection{\label{subsec:Analyis_158Pm}\texorpdfstring{${}^{158}$Pm}{158Pm} $\xrightarrow{}$ \texorpdfstring{${}^{158}$Sm}{158Sm}}

\begin{figure}
    \centering
    \includegraphics[scale=0.30]{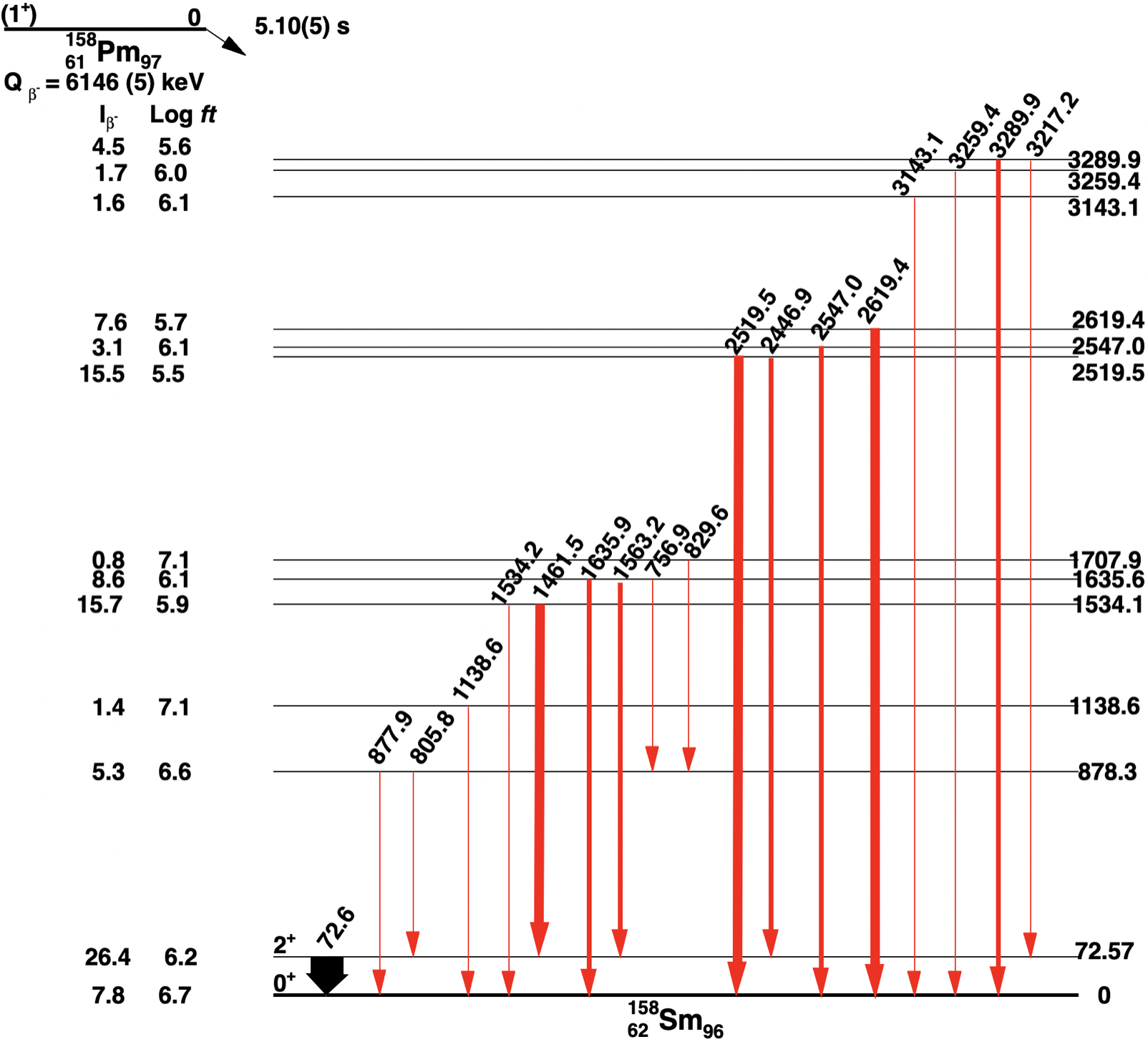}
    \caption{ Level scheme following ${}^{158}$Pm $\beta$-decay as determined in the present work. The 72.6~keV $\gamma$-ray is confirmed, but all other transitions are observed for the first time. Spins and parities of ${}^{158}$Sm states are taken from Ref.~\cite{Simpson2009} and ${}^{158}$Pm is from this work. $Q_{\mathrm{\beta^{-}}}$ is obtained from Ref.~\cite{Wang_2021}}
    \label{fig:158Pmdecaysc}
\end{figure}

The decay scheme of ${}^{158}$Pm deduced from the present experiment is shown in Fig.~\ref{fig:158Pmdecaysc}. To isolate the ${}^{158}$Pm decay component from other rapidly decaying, beam-related activities, a $\beta$-$\gamma$ coincidence spectrum was constructed using events recorded exclusively during the beam-off period.
The areas of the $\gamma$-ray peaks were extracted using the GF3 least-squares peak-fitting program from the RADWARE analysis package \cite{RADFORD1995}. The $\gamma$-ray intensities were then determined by correcting the fitted peak areas for the corresponding $\gamma$-ray detection efficiencies. The resulting relative $\gamma$-ray intensities, $I_{\gamma}$, reported in Table~\ref{tab:158Sm_gamma_I}, are normalized to $I_{\gamma}=1000$ for the 73-keV transition.
To determine the absolute $\gamma$-ray-plus-conversion-electron intensities, $I_{(\gamma+\textrm{ce})}$, and the $\beta$-feeding intensities, I$_{\beta}$ the total number of ${}^{158}$Pm ions implanted by the time the beam was switched off ($t=22$~s) would ideally be required. However, the implantation and detection configuration makes it difficult to determine the absolute number of implanted ${}^{158}$Pm ions with sufficient precision. Consequently, the normalization was based instead on the total number of detected $\beta$ particles attributed to the parent ${}^{158}$Pm decay during the beam-off counting period.
The number of detected $\beta$ particles was determined by fitting the $\beta$-tape time-distribution histogram over the beam-off interval with a function incorporating the decay of ${}^{158}$Pm and a constant background contribution. This analysis yielded $5.84(6)\times10^{5}$ $\beta$ events attributed to the decay of implanted ${}^{158}$Pm ions and recorded in the plastic scintillator during the beam-off counting period. 
The $\gamma$-ray intensities were corrected for internal conversion only for the 73-keV transition, for which the conversion contribution is significant. The internal conversion coefficient was calculated to be 7.70(23) using BrIcc \cite{KIBEDI2008}, assuming a pure $E2$ multipolarity for this transition. For the higher-energy $\gamma$ rays, internal conversion was considered negligible and was therefore not included in the intensity calculations.
The absolute $I_{(\gamma+\textrm{ce})}$ intensities reported in Table~\ref{tab:158Sm_gamma_I} were determined using the number of detected $\beta$ particles.
The direct $\beta$-feeding intensities, $I_{\beta}$, to individual excited states were determined from the absolute intensity balance at each level. Specifically, the total intensity depopulating a given level was compared with the total intensity feeding that level from higher-lying states. The difference between these intensities was assigned to the direct $\beta$ feeding of the level.
The direct $\beta$ feeding to the ground state was determined separately because the ground-state-to-ground-state transition does not emit $\gamma$ rays. The sum of the direct $\beta$-feeding intensities to all identified excited states was subtracted from 100\%, and the remaining intensity was assigned to the ground-state-to-ground-state $\beta$ transition. The resulting $I_{\beta}$ values and corresponding $\log ft$ values are reported in Table~\ref{tab:158Sm_gamma_I}.
Because the $\beta^{-}$-decay $Q$ value, $Q_{\beta^{-}}$, exceeds 6~MeV, unobserved feeding from higher-lying states may contribute to the decay scheme. Accordingly, the reported $\beta^{-}$-feeding intensities, $I_{\beta}$, should be regarded as lower limits, while the corresponding $\log ft$ values should be regarded as upper limits.

\begin{table}
\centering
\begin{ruledtabular}
\begin{tabular}{c|c|c|c|c|c}
E$_{x}$  & E$_{\gamma}$& $I_{\gamma}$& $I_{(\gamma + \textrm{ce})}$    & I$_{\beta}$  & log~\textit{ft} \\
(keV) &(keV)& (rel. units) & (\%) & (\%) \\
%This work & This work &  This work & This work & This work\\
\hline
0.0 & - & - & - &7.8(31)  &  6.7 \\
% \hline
72.57(27) & 72.6 & 1000(51) & 47.8(28)& 26.4(23) & 6.2\\
% \hline
878.3(3) & 805.8 & 1128(59)& 6.2(3) & 5.3(5) & 6.6\\
 & 877.9 & 398(22)& 2.2(1) &  & \\
% \hline
1138.6(5) & 1138.6 & 258(15)& 1.4(1) & 1.4(1) & 7.1 \\
% \hline
1534.1(4) & 1461.5 & 1062(56) & 5.8(3)& 15.7(9) & 5.9 \\
 & 1534.2 & 1806(94) & 9.9(5)&  &  \\
% \hline
1635.6(3) & 756.9 & 414(23) & 2.3(1) & 8.6(5) & 6.1  \\
 & 1563.2 & 489(28) & 2.7(2) &  & \\
 & 1635.9 & 655(36) & 3.6(2) &   & \\
% \hline
1707.9(6) & 829.6 & 143(9) & 0.8(1) & 0.8(1) & 7.1 \\
% \hline
2519.5(4) & 2446.9 & 922(51) & 5.1(3)  & 15.5(9) & 5.5 \\
 & 2519.5 & 1908(100) & 10.5(6) & &  \\
% \hline
2547.0(5)	&2547.0& 556(32) &3.1(2)	&  3.1(2) &  6.1\\
% \hline
2619.4(5)	&2619.4& 1391(74) & 7.6(4)	& 7.6(5) & 5.7 \\
 %\hline
3143.1(5)&	3143.1 & 286(19) & 1.6(1)	&  1.6(1) & 6.1\\
 %\hline
3259.4(5)&	3259.4 & 304(20) &	1.7(1) & 1.7(1) & 6.0\\
% \hline
3289.9(4)&	3217.2 &287(19) &	1.6(1)&  4.5(3) & 5.6\\
	&  3289.9 & 537(32) & 2.9(2)	 &  & \\
%\hline
\end{tabular}
\end{ruledtabular}
\caption{E$_{x}$, of the ${}^{158}$Sm and related decay and feeding properties obtained in this work. For each $\gamma$ ray the energy, E$_{\gamma}$ and $\gamma$-ray intensity, I$_{\gamma}$ relative to the 73~keV $\gamma$-ray intensity is listed. Note that the absolute $I_{(\gamma + \textrm{ce})}$ in column 4 is derived under the assumption that the 73~keV $\gamma$-ray transition pure $E2$ multipolarity. Interval conversion is not considered for rest of the gamma rays. Measured $\gamma$-ray energies listed in column 2 are accurate to within $\pm$ 0.5~keV. 
The $\beta^{-}$ intensities should be taken as upper limits and log~\textit{ft} values should be taken as lower limits considering possible unobserved feeding.}
\label{tab:158Sm_gamma_I}
\end{table}

\subsection{\label{subsec:Analyis_158Nd}\texorpdfstring{${}^{158}$Nd}{158Nd} $\xrightarrow{}$ \texorpdfstring{${}^{158}$Pm}{158Pm}}

\begin{figure}
\includegraphics[scale=0.23]{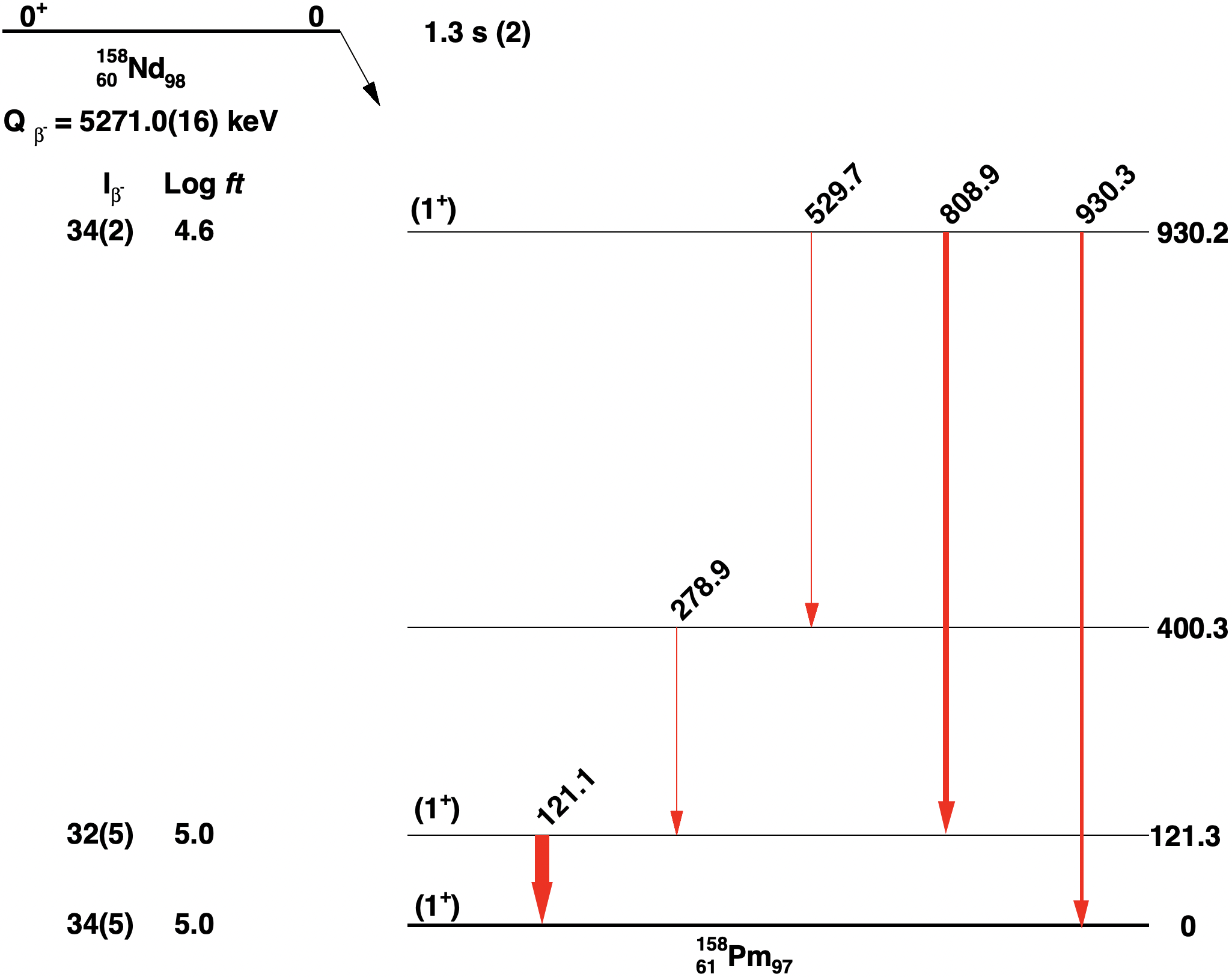}
\caption{\label{fig:decayscheme} Level scheme following ${}^{158}$Nd $\beta$-decay as determined in the present work. All the $\gamma$-ray transitions are observed for the first time. Spins and parities of ${}^{158}$Pm states are from this work.
The newly assigned spin and parity to the ground and excited state in ${}^{158}$Pm are shown, which are considered tentative. The $\beta^{-}$ intensities should be taken as upper limits and log~\textit{ft} values should be taken as lower limits considering possible unobserved feeding. 
$Q_{\beta^{-}}$ obtained from Ref.~\cite{Wang_2021}}
\end{figure}

The decay scheme of ${}^{158}$Nd deduced from the results of the present experiment is shown in Fig.~\ref{fig:decayscheme}.
For ${}^{158}$Nd, a coincidence $\beta$-$\gamma$ spectrum was constructed using events recorded during the beam-on time period. This time window was intentionally selected because $\gamma$-ray transitions associated with the decay of ${}^{158}$Nd are most prominently observed during this interval. The procedure introduced in the previous section (\ref{subsec:Analyis_158Pm}) was followed and the resulting relative $\gamma$-ray intensities, $I_{\gamma}$, reported in Table~\ref{tab:gamma_158Nd}, are normalized to $I_{\gamma}=1000$ for the 121-keV transition.
To determine the absolute $\gamma$-ray-plus-conversion-electron intensities, $I_{(\gamma+\textrm{ce})}$, and the $\beta$-feeding intensities, I$_{\beta}$ the number of detected $\beta$ particles during the beam-on period was obtained by fitting the $\beta$-tape time distribution histogram corresponding to beam on time window. The $\beta$-tape time distribution histogram was fitted with a function that includes constant background, constant rate of implantation, build up and decay for ${}^{158}$Nd and ${}^{158}$Pm. A total of $3.55(2)\times10^{4}$ $\beta$ events attributed to the decay of implanted ${}^{158}$Nd ions were recorded in the plastic scintillator during the beam-on counting interval. The $\gamma$-ray intensities were corrected for internal conversion while assuming pure $M1$ multipolarity for all transitions. The corresponding internal conversion coefficients of 0.897(16), 0.0902(13), 0.01717(24), 0.00606(9), and 0.00434(6) were calculated using BrIcc \cite{KIBEDI2008}.
The absolute $I_{(\gamma+\textrm{ce})}$ intensities reported in Table~\ref{tab:gamma_158Nd} were determined using the number of detected $\beta$ particles.
The direct $\beta$-feeding intensities, $I_{\beta}$, to individual excited states were determined from the absolute intensity balance at each level. 
The $\beta$-feeding intensities, $I_{\beta}$, and the corresponding log~\textit{ft} values are reported in the Table~\ref{tab:gamma_158Nd}. The $\beta^{-}$ intensities, $I_{\beta}$ should be considered as upper limits, and associated log~\textit{ft} values should be considered as lower limits due to possible unobserved feeding from higher lying levels, as the decay $Q_{\mathrm{\beta^{-}}}$-value is > 5 MeV.

The fact that prompt $\beta$-$\gamma$-$\gamma$ coincidences (400~ns time window) were observed between the 121~keV $\gamma$-ray and 279, 530, and 809~keV transitions indicate that the 121~keV $\gamma$-ray seen in this work is not from the direct decay of a long-lived isomeric state on the timescale of $\mu$s or longer. However, the delayed transition observed at RIKEN \cite{Yokoyama2015} has exactly the same energy, 121.1(3) keV vs. 121.1(5)~keV. It is unlikely there are two distinct $\gamma$-rays so close in energy. Additionally, the RIKEN study did not see any of the other transitions found in this work. The state from which the 121~keV $\gamma$-ray originates appears to be is populated in $\beta$-decay, where it reflects the parent ${}^{158}$Nd lifetime (as seen in the present study) and also can be populated from a long-lived isomer (as seen in the RIKEN study) that is populated through the fragmentation reaction but not in our $\beta$-decay study. This will be discussed more in Section \ref{sec:discuss}. 

\begin{table}[H]
\begin{ruledtabular}
\begin{tabular}{c|c|c|c|c|c}
\centering
 E$_{x}$ & E$_{\gamma}$ & $I_{\gamma}$ & $I_{(\gamma + \textrm{ce})}$ &   I$_{\beta}$ & log~\textit{ft}\\
(keV)&(keV)& (rel. units) & (\%) & (\%) & \\
\hline
%& & &  & \\
0.0 & - & -& - &  34(5)  &  5.0 \\
%& & &  & \\
%\hline
%& & &  & \\
121.3(4)  & 121.1 & 1000(72) & 58(4)  & 32(5) &   5.0  \\
%& & & & \\
%\hline
%& & & & \\
400.3(5)  & 278.9 & 116(35) & 4(1) &  - &  - \\
%& & &  & \\
%\hline
%& & &  & \\
930.2(4)  & 529.7 & 123(27) & 4(1)  &  34(2) &   4.6  \\
  & 808.9 & 728(52) & 22(2) &   \\
  & 930.3 & 262(36) & 8(1) &   \\
%& & &  & \\
%\hline
\end{tabular}
\end{ruledtabular}
\caption{Level energy, E$_{x}$, of the levels obtained for ${}^{158}$Pm in this work. For each $\gamma$ ray the energy, E$_{\gamma}$, $\gamma$-ray intensity, I$_{\gamma}$ relative to the 121~keV $\gamma$-ray intensity is listed. Note that the absolute $I_{(\gamma + \textrm{ce})}$ in column 4 is derived under the assumption that all the $\gamma$-ray transitions are pure $M1$ multipolarity. Measured energy values accurate within $\pm$ 0.5~keV. More precise half-life of 0.820$^{+15}_{-36}$~s \cite{Wu2017} used in log~\textit{ft} calculation.
The $\beta^{-}$ intensities should be taken as upper limits and log~\textit{ft} values should be taken as lower limits considering possible unobserved feeding.}
\label{tab:gamma_158Nd}
\end{table}

% ==============================================================
% DISCUSSION
% ==============================================================
\section{\label{sec:discuss}Discussion}

The central goal of this work was to establish the proposed isomeric state in ${}^{158}$Pm and the spin and parity of its ground state. To address this question, the $\beta$-feeding into ${}^{158}$Pm (${}^{158}$Nd $\rightarrow$ ${}^{158}$Pm) and $\beta$-decay from ${}^{158}$Pm (${}^{158}$Pm $\rightarrow$ ${}^{158}$Sm) were measured absolutely. Furthermore, three different experimental data sets \cite{Bhattacharyya2018, Yokoyama2015, Orford2020} and theoretical guidance from the Nilsson model need to be reconciled to reach an understanding of the structure of ${}^{158}$Pm. The RIKEN experiment \cite{Yokoyama2015} found many new isomers in the 10’s of microsecond regime and, in many cases identified their $\gamma$ decay. For ${}^{158}$Pm, a strong single transition, at 121.1(3)~keV was distinct. Inspection of the implant-decay time correlation shows there is no significant decline in count rate during the inspection time (16 microseconds), suggesting the state has a lifetime in the 100’s of microseconds regime. The lifetime cannot be very much longer, or the decays would be so spread in time that there would be significantly fewer events in the inspection window. The Penning Trap experiment \cite{Orford2020} also found several long-lived isomers in neighboring nuclei in this mass region, but none in ${}^{158}$Pm, suggesting that the isomer had probably decayed during transit through the CARIBU mass spectrometer ($\sim$ 50~ms separation time) and so no isomeric states remained by the time the mass measurement was made. Combining these two observations leaves a limited time window, $\text{0.1~ms} < T_{1/2} < \text{10~ms}$, where the experiments can be reconciled.

On the theoretical side, the Nilsson model reliably predicts the states near the proton and neutron Fermi surfaces. Figure \ref{fig:158Nd_NelssonLevels} shows a result of such a calculation. These predictions can be tested by examining the extensive data on neighboring odd-$Z$ and odd-$N$ nuclei, especially in the direction towards nuclei nearer stability. The predictions seem robust as the deformation is large, axial, and stable. Specifically, for ${}^{158}$Pm with $Z=61$ and $N=97$ the prediction is for the last odd-proton to be in the $\frac{5}{2}[532]$ state and the neutron in the $\frac{5}{2}[523]$ state. Coupling these quasi-particles using the Gallagher-Moszkowski rule \cite{Gallagher1958} suggests a J$^{\pi}$=0$^{+}$ ground state with a J$^{\pi}$=5$^{+}$ isomer at 150-200~keV in excitation. Following the same approach, the neighboring odd-odd isotope ${}^{156}$Pm is predicted to have a spin J$^{\pi}$=4$^{+}$ ground state with a J$^{\pi}$=1$^{+}$ excited isomer which is found in experiment at 150~keV with a lifetime of $T_{1/2}$ < 5~s \cite{Shibata2007, Orford2020}. Similarly, the isotone {${}^{160}$Eu is predicted to have a spin J$^{\pi}$=5$^{-}$ ground state with a J$^{\pi}$=0$^{-}$ isomer. In fact, the isomer is found at 93~keV with $T_{1/2}$=38~s \cite{Hartley2018, Orford2020}. 

\begin{figure*}
    \centering
     \includegraphics[scale=0.45]{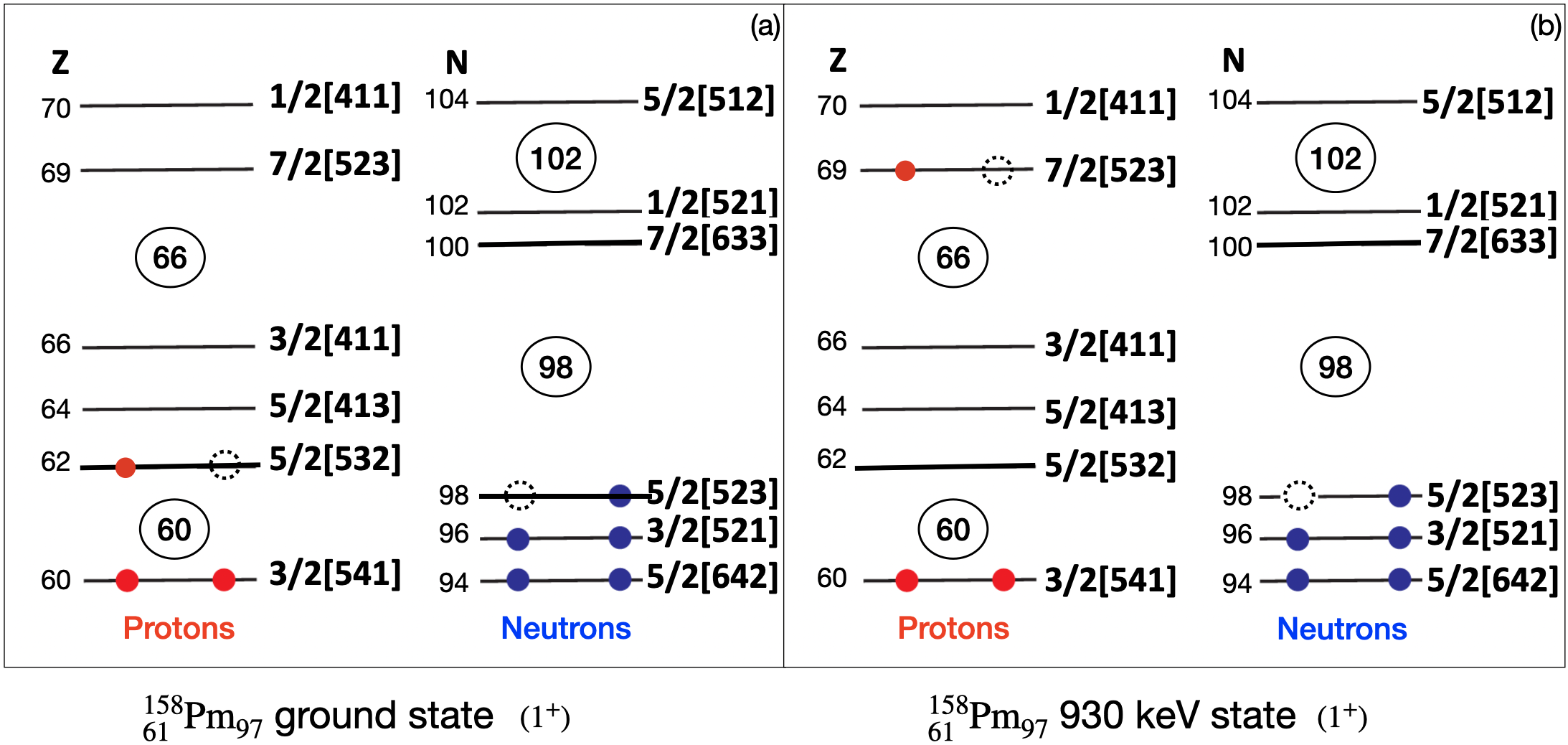}
    \caption{Empirical single-particle levels near the proton and neutron Fermi surface for ${}^{158}$Pm \cite{Orford2020, Hartley2018, ZHANG2019, Liu2020}. The red-colored circles represent protons, the blue-colored ones neutrons, and the dashed circles represent the valance spaces. (a) In the ${}^{158}$Pm ground state, a neutron is in the $\frac{5}{2}[523]$ Nilsson orbital and a proton is in the $\frac{5}{2}[532]$. (b) For the 930~keV excited state, a neutron in $\frac{5}{2}[523]$ Nilsson orbital in ${}^{158}$Nd transitions to a proton in $\frac{7}{2}[523]$ Nilsson orbital in ${}^{158}$Pm. Figure adapted from \cite{Orford2020}.}
    \label{fig:158Nd_NelssonLevels}
\end{figure*}

The current $\beta$-decay experiment adds important new insights into the isomer puzzle, both on its existence and lifetime. Most importantly, all of the observed $\beta$-decay branches from the J$^{\pi}$=0$^{+}$ ${}^{158}$Nd parent ground state are fast, with log~\textit{ft} values < 5.0. While it is probably the case that there is unobserved “pandemonium” feeding from higher-lying states, these fast decay rates can only correspond to “allowed” $\beta$ decay, constraining the new states in ${}^{158}$Pm to have J$^{\pi}$=0, 1$^{+}$.
Sood et al.~\cite{SOOD1989} reviewed cases of even-even deformed nuclei $\beta$-decaying to odd-odd daughters. They found the fastest decays lay in a distinct category in which the weak decay occurs between a neutron with $\Omega$= $\Lambda$ - 1/2 to a proton with $\Omega$= $\Lambda$ + 1/2, with both having the same spatial Nilsson quantum numbers. These fast $\beta$-decays are called single particle spin-flip allowed unhindered (a.u.) transitions \cite{Fujita1970}. The log~\textit{ft}s of spin-flip allowed unhindered (a.u.) in this region are found to be less than 5.0 and greater than 4.6 \cite{Sood1989ADNDT}. According to $Z$=60 systematics \cite{NSR1993Greenwood, SHIBATA1993}, and other rare-earth even-even to odd-odd $\beta$-decays \cite{HANSEN1966, ANDREJTSCHEFF1968}, these a.u. decays lead to $\beta$-population of 1$^{+}$ states in the daughter nuclei. Specifically, in the ${}^{158}$Nd decay, the neutron Fermi surface is at the $\frac{5}{2}[523]$ Nilsson level as shown in Fig.\ref{fig:158Nd_NelssonLevels}. The ground-state-to-ground-state decay would be to the lowest available unoccupied proton state, the $\frac{5}{2}[532]$ level, which is “allowed” but not an a.u. decay. However, the $\beta$-decay of a neutron can undergo a spin-flip $\beta$-decay transition and occupy the $\frac{7}{2}[523]$ proton orbital in the daughter. This is an a.u. transition. The calculation indicates this level lies about 1~MeV above the ground state. In this experiment we find that the largest decay matrix element goes to a 930-keV excited state with a log~\textit{ft} value of 4.6, well aligned with a.u. systematics. Furthermore, the log~\textit{ft} = 5.0 for the 121-keV excited state, which is reasonably aligned with a.u. systematics. Consequently, we assign a spin and parity of 1$^{+}$ to these levels. The 930-keV state then de-excites via three $\gamma$-rays (530, 809, and 930~keV) as shown in Fig.~\ref{fig:decayscheme}. Among the three of them the 809-keV $\gamma$-ray is the most prominent, connecting the 930~keV~(1$^{+}$)~$\xrightarrow{\mathrm{809~keV}}$~121~keV~(1$^{+}$) states. 
The ground state spin-parity of ${}^{158}$Pm is predicted \cite{Orford2020} to be either 0$^{+}$ or 1$^{+}$. 
The Gallagher–Moszkowski rules that describe how the angular momenta of an unpaired proton and an unpaired neutron couple in deformed odd-odd atomic nuclei are applied to determine the favorable configuration. In general, the configuration in which the intrinsic spins of the two nucleons are aligned tends to have lower energy than the anti-aligned configuration. 
The 0$^{+}$ arises from the Gallagher–Moszkowski \cite{Gallagher1958} rules on a two quasi-particle state with configuration $ \pi \frac{5}{2}[532]\;\otimes \; \nu\frac{5}{2}[523]$ as shown in Fig.~\ref{fig:158Nd_NelssonLevels}. The favored energy orientation according to the Gallagher-Moszkowski \cite{Gallagher1958} splitting rules is $K$=0$^{+}$ and $J$=0$^{+}$. However, since the $K$ quantum number is 0, a Newby \cite{Newby1962} energy shift may be relevant to this configuration assignment. It was theoretically interpreted by Orford et al.~\cite{Orford2020} that the ground state of ${}^{158}$Pm could be 1$^{+}$ as well. According to Goel et al.~\cite{Goel_Jain_1991}, experimental Newby energy shifts in the $A=158$ region are in the range of -28~keV. 
By assuming a rotational structure the 1$^{+}$ excitation would be expected at $\approx20$~keV.
Consequently, the ground state appears to be interchanged with a closely spaced excited 1$^{+}$ state of the $K$=0 rotational band. 
The subsequent $\beta$-decay of the ${}^{158}$Pm ground state to states in ${}^{158}$Sm has significant branches both to the ground state J=0 and first excited state J=2 so rules out a J$^{\pi}$=0$^{+}$ assignment for the parent, and must also have J$^{\pi}$=1$^{+}$. 

\begin{figure}[H]
\includegraphics[scale=0.45]{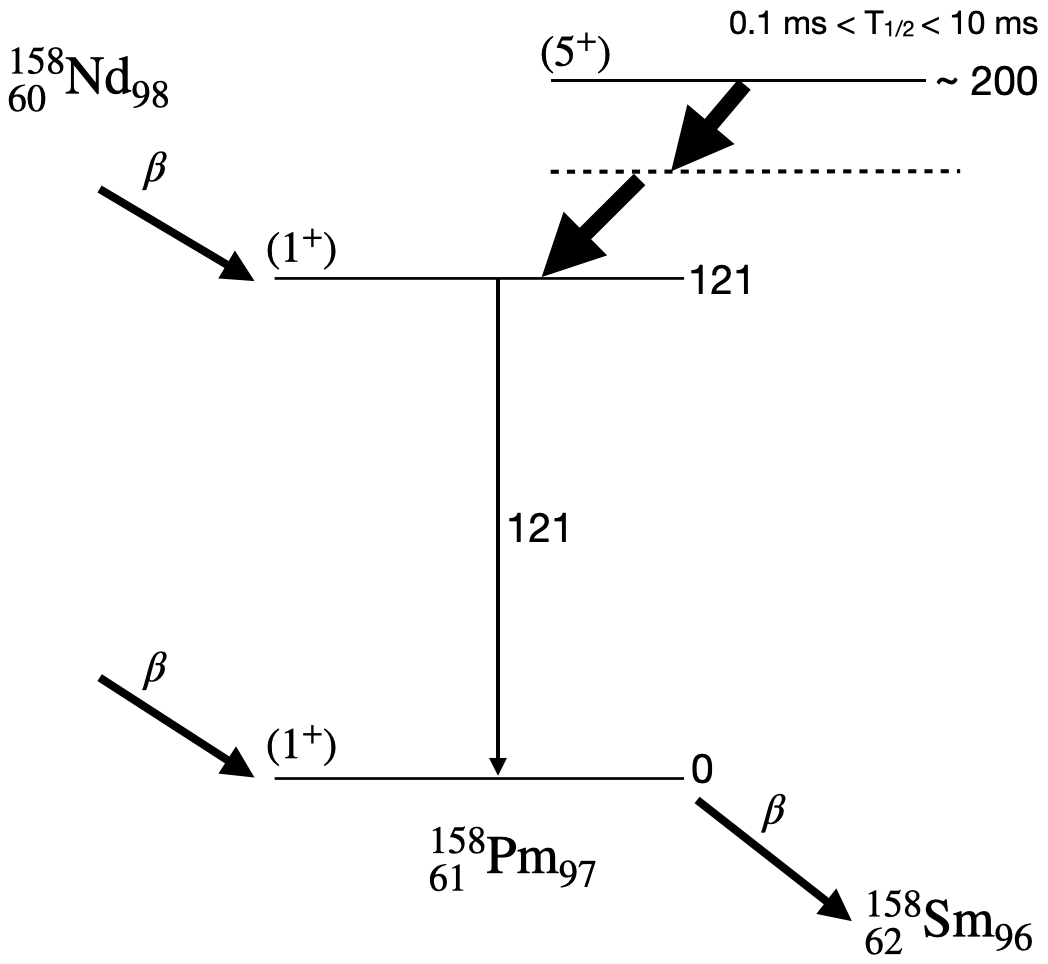}
\caption{\label{fig:158Pm_proposed_isomer}Feeding of the 121~keV level via ${}^{158}$Nd $\beta$-decay and a possible 5$^{+}$ isomeric level in ${}^{158}$Pm. See text for details.}
\end{figure}

With these new levels in ${}^{158}$Pm and their spins and parities we can return to the puzzle as to why the 121~keV $\gamma$ ray appears “delayed” in one study and “prompt” in another. This can only be resolved if the actual parent state is not isomeric but can be populated either from the true isomeric state in fragmentation, with the accompanying delay, but also directly in $\beta$-decay as this study with no delay. The isomer must have high spin, (J > 4) otherwise it would have a dominant and not highly converted ($\alpha$ < 10) $\gamma$ transition. This is not consistent with the 121-keV transition, as it would be always isomeric. Such an isomer, suggested by the Nilsson model to have J=5, would not be populated in $\beta$-decay. Figure \ref{fig:158Pm_proposed_isomer} schematically shows this possibility. The body of data, from fast-beam isomer studies, mass measurements, and $\beta$ decay can only be reconciled if there is an additional transition, or transitions, to which neither of the experiments are sensitive. For example, if the proposed J$^{\pi}$ = 5$^{+}$ isomer lies a few 10’s of keV above the level emitting the 121-keV $\gamma$ ray its decay would be highly converted. If the transition energy is greater 38~keV, the $K$-shell ionization energy for Pm, then $K_{\alpha}$ X-rays would have been seen in the RIKEN experiment, with a 1:1 intensity compared to the 121-keV $\gamma$ ray. This does not seem to be the case. Combining the restrictions on lifetime, the lack of strong Pm X-rays, and the lack of a direct ground-state isomeric decay is challenging. A single low-energy $E4$ decay from a J$^{\pi}$=5$^{+}$ isomer to a J$^{\pi}$=1$^{+}$ state can be excluded as it would have a very long lifetime of many minutes. Most likely, and consistent with all observations, there is a cascade of two low energy quadrupole decays of roughly single-particle strength.

The “in-beam” study of Bhattacharayya et al.~\cite{Bhattacharyya2018} found several prompt $\gamma$-ray transitions associated with ${}^{158}$Pm following population in the ${}^{238}$U+$^{9}$Be fragmentation reaction followed by mass and elemental separation and identification using the VAMOS spectrometer. The $\gamma$-ray singles spectrum suggests members of a rotational band, with candidates for dipole and quadrupole cascades. The energies of the transitions are very similar to those found in high-K bands in the neighboring odd-odd ${}^{152,154,156}$Pm isotopes, so likely correspond to a rotational band built on the proposed K=5 isomer and not the ground state. The unpaired nucleons in these bands suppress the normal pairing fields found in neighboring even-even nuclei making the moments of inertia ~60-70 percent larger. This fragmentation reaction used at GANIL \cite{Bhattacharyya2018}, though at a much lower energy than the RIKEN study, still favor populating very high spin states which would de-excite to the isomer. If the ${}^{158}$Pm $\gamma$ rays in the fragmentation study (see Fig.11(d) in Ref.\cite{Bhattacharyya2018}), are from high-spin states situated above the isomer it would explain why they are not seen in the current decay study.

% ==============================================================
% CONCLUSION
% ==============================================================

\section{\label{sec:conc}Conclusion}

The $\beta$-decay of ${}^{158}$Nd has been studied for the first time in considerable detail. Three states were directly populated in the daughter with roughly equal intensity and found to have large decay matrix elements with log~\textit{ft} values $\approx$ 5.0. The most intense $\gamma$-decay had an energy 121.1(5)~keV, which was in prompt coincidence with both the $\beta$-radiation and other $\gamma$-rays. A transition of the same energy is known from a previous isomer experiment with a lifetime $T_{1/2}$ > 16 ~$\mu s$, suggesting that the 121~keV emitting state can be fed from both an isomer and $\beta$-decay. 
The combined data suggest that an high-angular-momentum isomer, likely J$^{\pi}$=5$^{+}$, exists in ${}^{158}$Pm that lies at abut 200~keV in excitation energy with a lifetime in the range of 0.1~ms < $T_{1/2}$ < 10~ms.
The subsequent ${\beta}$-decay of the ${}^{158}$Pm ground state to excited states in ${}^{158}$Sm is consistent with an assignment of J$^{\pi}$=1$^{+}$.
The $\beta$-decay of ${}^{158}$Pm was also studied and level scheme was significantly extended adding eleven new levels and seventeen new $\gamma$-ray transitions.
% ==============================================================
% ACKNOWLEDGEMENTS
% ==============================================================

\begin{acknowledgments}

This work is supported by the United States Department of Energy, Office of Science, Office of Nuclear Physics under award No. DE-FG02-94ER40848(UML), DE-AC02-98CH10886 (BNL), DEAC02-06CH11357 (ANL), DE-SC0021315(LSU) DE-AC52-07NA27344 (LLNL) and NSF grant No. PHY-2208137 (USNA). The Australian Research Council Grant No. DP210101201 and the International Technology Center Pacific (ITC-PAC) under Contract No. FA520919PA138 (ANU).

The views expressed in this article are those of the authors and do not reflect the official policy or position of the U. S. Naval Academy, Department of the Navy, the Department of War, or the U. S. Government.
\end{acknowledgments}

% ==============================================================
% REFERENCES
% ==============================================================

\bibliography{references}

\end{document}